\documentclass{article}

\usepackage{arxiv}

\usepackage{cite}
\usepackage{amsmath,amssymb,amsfonts}
\usepackage{algorithmic}
\usepackage{graphicx}
\usepackage{textcomp}
\usepackage{xcolor}
\usepackage{subcaption}
\usepackage{url}  

\def\BibTeX{{\rm B\kern-.05em{\sc i\kern-.025em b}\kern-.08em
    T\kern-.1667em\lower.7ex\hbox{E}\kern-.125emX}}
\usepackage{hyperref}

\title{Privacy-Preserving Smart Insoles for Monitoring Mobility and Fall Risk in Dementia Care\\

}

\author{{Jaden Huang}\\
{Noble and Greenough School}\\
Dedham, MA 02026, USA \\
jhuang28@nobles.edu
\and
{Edwin Rios}\\
\textit{Dept. of Electrical \& Computer Engineering} \\
\textit{Worcester Polytechnic Institute}\\
Worcester, MA 01609, USA \\
earios1@wpi.edu
\and
{ Fengpei Yuan}\\
\textit{Dept. of Robotics Engineering} \\
\textit{Worcester Polytechnic Institute}\\
Worcester, MA 01609, USA \\
fyuan3@wpi.edu
}

\begin{document}
\maketitle

\begin{abstract}
Individuals living with dementia often exhibit poor gait and erratic step timing, significantly increasing their risk of falls, raising the cost of healthcare, diminishing independence, and jeopardizing safety. For tracking gait in real-world situations, wearable sensing technologies provide a useful alternative to vision-based systems. However, existing wearable devices such as wristbands or pendants are often forgotten or rejected by residents due to the stigma of being tracked. This work represents the initial stage of a long-term project that uses a custom, comfortable and convenient smart insole to enable real-time gait therapy and fall-related risk detection. The insole integrates an inertial measurement unit and a 16-point plantar-pressure array to capture high-resolution gait dynamics. We present a new labeled dataset of six clinically relevant activities that were gathered using this device, and we compare classical and deep learning models for classification performance. These models include Logistic Regression, Random Forest, LSTM, GRU, CNN-LSTM, and Transformer architectures. Results demonstrate that deep learning models, particularly hybrid and recurrent architectures, achieve the highest classification performance. Our results show that the insole-based system is capable of real-time mobility monitoring and fall risk assessment. It has the potential to bridge the gap between clinical safety and resident privacy in dementia care.
\end{abstract}

\keywords{Privacy-Preserving Wearable Sensing \and Gait and Fall Risk Monitoring \and Dementia Care}

\section{Introduction}
Individuals with Alzheimer’s disease and other dementia often suffer from impaired gait and are twice as likely to fall compared to cognitively intact older adults [1]. These frequent falls reduce their independence and safety and ultimately reduce their quality of life. In addition, falls are one of the leading causes of hospitalization among older adults with dementia, driving healthcare costs for patients and their families. Gait is a complex behavior that depends on the motor system, sensory control, and cognitive function interacting simultaneously [2]. The gait of dementia patients is characterized by slower walking speed [3] and more variability in stride length [4], both of which contribute significantly as major risk factors for falling [5].

This paper presents the first phase of a long-term project called STRIDE (Smart Tracking and Risk Identification for Dementia Elders), which aims to support gait therapy for patients with dementia. The wearable system used in this project not only detects postures and movements in real time, but also provides haptic feedback through built-in devices to guide patients' walking pace. Many people with dementia lose the ability to self-regulate the timing of their steps, so the system is intended to deliver cues that improve gait stability. Comfort and convenience are essential, especially for older adults with cognitive impairment. For this reason, a smart insole that is unobtrusive and automatically worn whenever the patient puts on their shoes offers an advantageous alternative to smartwatches, waist belts, or limb-mounted sensors that are bulkier and often forgotten or incorrectly worn. All monitoring and feedback functions are controlled from a smartphone interface, allowing caregivers to tailor the system to individual needs. Despite these strengths, the limited space available within the insole makes implementing onboard fall-related prediction models difficult, particularly given the substantial gait variability observed in dementia. The primary goal of this phase is therefore to establish reliable recognition of walking, sitting, standing, and transitions using the insole, and to detect unstable movement as an early sign of falls. 

The remainder of this paper is organized as follows: Section II provides background, and Section III describes the hardware design of the smart insole, data collection procedures, and data processing steps. Section IV lists the machine learning models used and Section V presents the performance results, followed by  conclusions in Section VI. 

\section{Related Work}

The research area of assessing gait and risk of falling in older adults is currently active, but there are still important gaps. Vision-based systems have been explored, with a study using Kinect-based sensors to record walking for a period of two weeks in a dementia care unit and extracting features such as lateral margin of stability and step time variability [6]. Although the study was successful in showing that such features are important markers of short-term fall risk, vision-based systems introduce privacy concerns for patients, making them unsuitable for many memory care centers.

A more practical approach is the use of wearable sensors. This approach not only results in lower costs but also allows for the collection of high-frequency data. A systematic review found that such sensors can objectively assess the risk of falls in older adults with or without cognitive impairment. For example, a study focused on people with Parkinson’s disease demonstrated the effectiveness of a biofeedback device for evaluating and improving gait patterns, although the device was worn on the lower back [7], a placement that may not be ideal for individuals with dementia. Other wearable systems used for activity detection include smartphones [8], sensors placed on the feet, shins, and thighs [9], and devices worn around the waist [10]. These alternatives present challenges for dementia patients, who may find such devices uncomfortable, intrusive, or confusing.

In real-world scenarios, older adults with cognitive impairment often struggle with adherence to visible wearable devices, such as wristbands or pendants. Many individuals dislike the feeling of being monitored, and thus either forget to wear the device or remove it during daily activities. These limitations reduce the effectiveness of conventional wearable systems for continuous monitoring in dementia care.

Integrating the sensing system into an insole offers a more reliable and unobtrusive alternative. Caregivers only need to place the insole inside the patient’s shoe, ensuring consistent use without requiring the patient to remember or accept wearing a separate sensor. The insole form is comfortable, discreet, and familiar, reducing resistance while maintaining continuous data collection.

Although there is established research on categorizing activities using wearable devices, most work focuses on walking [11], sitting, standing, transitions, going up and down stairs [12], or cycling [13]. There is comparatively limited research focused specifically on fall detection in people with dementia. Existing studies often rely on data from healthy adults or post-surgical patients, populations that do not exhibit the pronounced gait variability seen in dementia, leading to increased false alarms.

Our approach uses a smart insole that is easy and comfortable to wear while enabling embedded real-time processing and haptic feedback. For the first phase of the project, we collected data in-house using a custom-built insole equipped with an IMU and 16 pressure sensors that capture detailed foot–ground interaction. These signals provide early indications of instability and help address the gait variability characteristic of dementia. The data is sampled at 60 Hz, a rate that captures both slower activities such as sitting and standing, as well as faster transitions between the two. This sampling frequency provides an advantage compared to the lower sampling rates used in other studies [14].

This research study makes the following contributions. First, it introduces the aforementioned custom smart insole. Second, it presents a labeled dataset containing six clinically relevant activities for dementia care, collected using the proposed device. Third, it includes a systematic comparison of classical machine learning and deep learning models for activity recognition, evaluating Logistic Regression, Random Forest, LSTM, GRU, CNN-LSTM, and Transformer architectures.

\section{Hardware Design and Data Collection}

The objective of this study is to recognize gait patterns, postures, and instability events using data collected from a smart insole. The system receives synchronized measurements from a the IMU and a pressure array and must label each window of sensor data with its corresponding activity. We frame this as a supervised time-series classification problem in which fixed-length windows of multivariate sensor signals are mapped to one of several activity classes, including walking, standing, sitting, postural transitions, unstable near-fall, and controlled falls. This section describes the methodology used in the study from the design of the smart insole to data acquisition procedures on an embedded platform.

\subsection{Hardware Design}

The smart insole was designed to be compact, low power, and suitable for continuous wearable use. To achieve this, we built the system around the Seeed Studio XIAO ESP32-S3, which integrates Espressif’s ESP32-S3 system-on-chip. This device includes a dual-core 32-bit Xtensa LX7 processor that runs at up to 240~MHz, 8~MB of PSRAM, and 8~MB of Flash memory. These qualities provide enough computational performance to run lightweight machine learning models directly on the device, allowing real-time inferences without relying on external hardware. The board’s reduced size, wireless connectivity, and integrated battery charging circuitry made it well suited for wearables.

To measure motion, the system uses an LSM6DS inertial measurement unit (IMU), chosen for its low power consumption and built-in machine learning core. The IMU provides accelerometer and gyroscope readings at the required sampling rate while consuming minimal current, which is essential for preserving battery life during operation.

\begin{figure}
    \centering
    \includegraphics[width=0.7\linewidth]{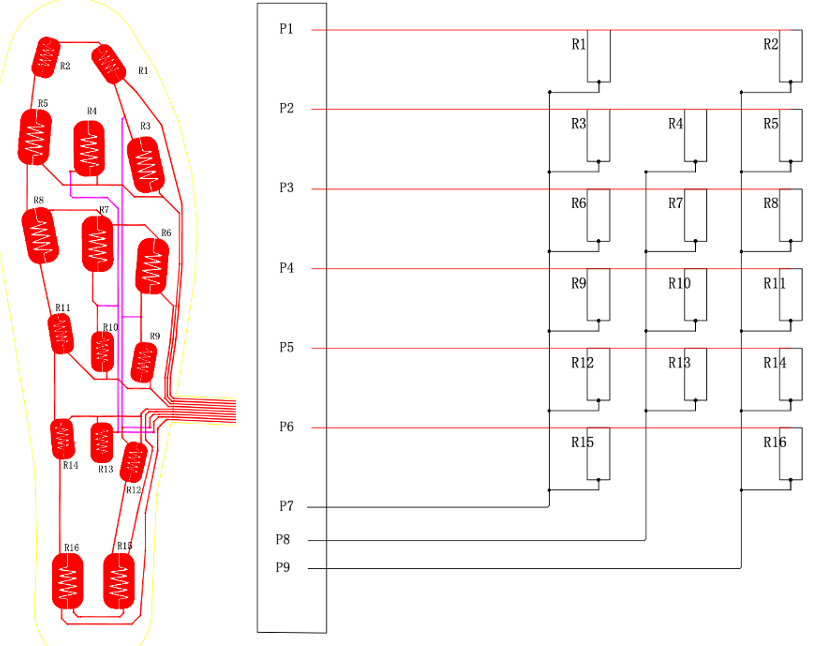}
    \caption{Custom 16-point plantar-pressure sensing insole. (Left) Layout of the 16 pressure sensing pads and routing traces connected to the flex connector. (Right) Electrical schematic of the 6×3 row–column matrix used to address each resistive sensing element (R1–R16).}
    \label{fig:insole}
\end{figure}

Plantar pressure is measured using a custom 16-point plantar sensor array, organized as a 6×3 matrix that captures the spatial distribution of foot–ground interaction forces, as illustrated in Fig. \ref{fig:insole} .

Instead of wiring each force-sensing resistor (FSR) directly to a dedicated analog input, which would use many pins, we designed a simple and efficient multiplexing scheme. The three columns of the matrix are connected to three ADC inputs on the ESP32-S3 through identical 47~k\(\Omega\) resistors. This resistance value was selected because it offers a good balance between sensitivity, signal stability, and low current consumption for each measurement.

The six rows of the matrix are controlled digitally through an MCP23008 I/O expander, which communicates with the microcontroller over I\textsuperscript{2}C. Since the development board has a limited number of available GPIO pins, the MCP23008 provides additional outputs that can be used to activate one row at a time. The reading process works as follows: the system sets one of the six rows to a high level through the expander, enabling only the FSRs in that row. The voltage across each active sensor is then read from the corresponding column through the ADC inputs. After sampling the three column values, the row is deactivated, the next row is enabled, and the process repeats. This sequential activation allows all 18 sensing points to be read using only three analog lines and the digital expander, reducing the wiring complexity and keeping the PCB form factor small.





After validating the electronics, a protective enclosure was designed and fabricated using 3D printing to secure both the PCB and the battery.
\begin{figure}
    \centering
\includegraphics[width=0.9\linewidth]{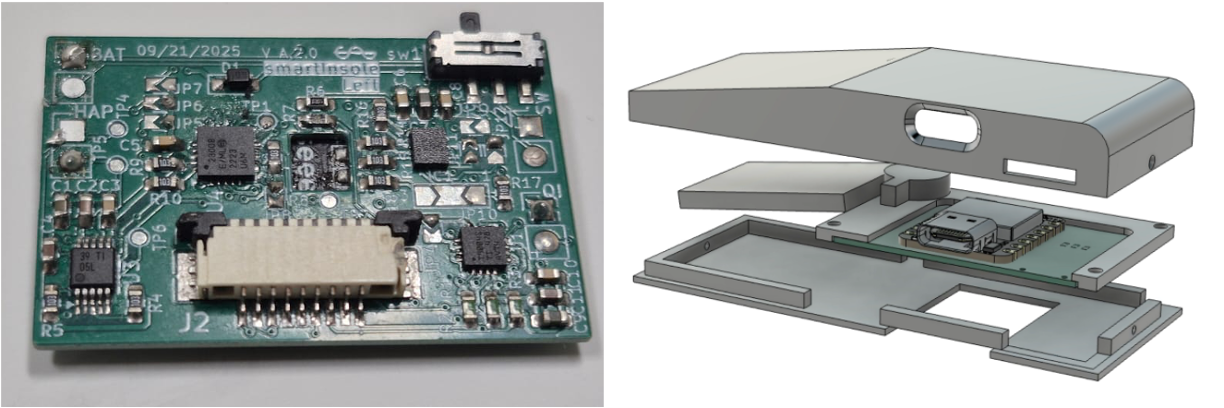}
    \caption{The 38 mm × 25 mm four-layer SMT PCB (left) integrates the sensing, power, and communication circuitry. The custom 3D-printed enclosure (right) is shown in an exploded view, revealing the internal placement of the PCB, battery, and haptic actuator.}
    \label{fig:placeholder}
\end{figure}

We experimented with several printable materials to achieve an insole structure that was comfortable, flexible, and durable enough for repeated walking. Our first prototypes were printed in TPU with a Shore hardness of 95A, which provided mechanical stability but proved too rigid for continuous use. We then explored additional manufacturing materials specifically developed for customized orthotics and comfort. In particular, we tested colorFabb varioShore TPU, a filament that incorporates a foaming agent and whose mechanical stiffness can be tuned through printing temperature, flow, and infill parameters. Prior studies have shown that this material enables variable-stiffness insoles and can be optimized to reduce and redistribute peak plantar pressure \cite{b14}. Based on these findings and our own trials, varioShore TPU offered a more suitable balance between comfort and structural support for embedding the sensing hardware.

\begin{figure}
    \centering
    \includegraphics[width=0.9\linewidth]{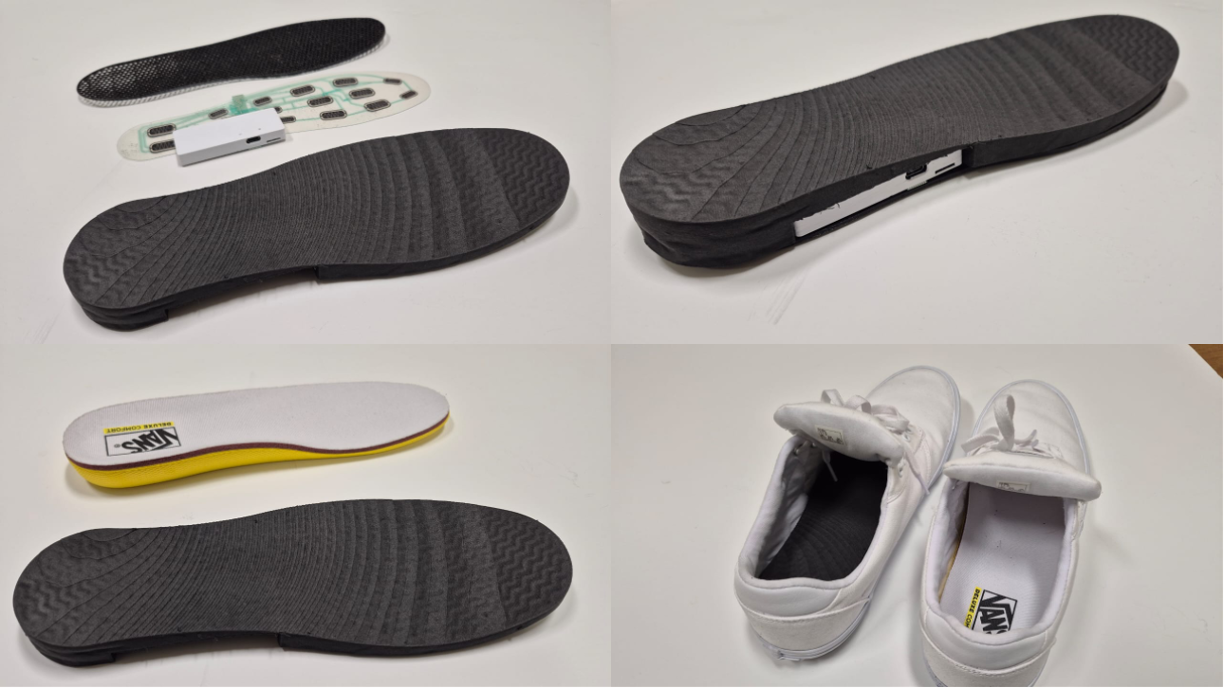}
    \caption{The picture shows the final assembly of insole inside a commercial shoe. The three-layer design accommodates the sensor matrix, cabling, and enclosure while preserving comfort and flexibility.}
    \label{fig:sandwich}
\end{figure}

Finally, a three-layer insole was modeled following the outline of a commercial shoe insert. The top layer is in contact with the user’s foot, the middle layer contains the electronics and the pressure sensor array connected through a flexible cable, and the bottom layer provides structural reinforcement. The fabrication process and final assembly of the smart insole are illustrated in Fig.~\ref{fig:sandwich}.

\subsection{Data Collection Protocol}

For this initial study, data was collected from 15 healthy adults of different ages. This study was approved by institutional IRB-26-0361. Although the target population for the long-term project is individuals with dementia, healthy participants were used in this phase to establish a baseline and validate the sensing and data collection pipeline. Future studies will extend this protocol to clinical populations.

The smart insole was placed inside a commercial shoe specifically selected for its internal volume, ensuring enough space to house the embedded electronics comfortably. All recordings were performed using the left foot. Sensor data was transmitted wirelessly to a laptop via Wi-Fi using a WebSocket interface, allowing for real-time monitoring and storage. The host computer recorded the incoming data stream directly into CSV files, generating one file per activity per participant. This organization simplified subsequent processing, segmentation, and labeling of the dataset.

Because wireless transmission introduces variability in packet delivery time, the raw sampling rate observed on the host computer was not always stable. The embedded device transmitted data at 80~Hz to provide a buffer above the required acquisition rate. On the host computer, the data that was received was then downsampled to 60~Hz to minimize the impact of packet loss and timing irregularities. Despite this strategy, some samples were lost or arrived with inconsistent timing intervals, but these issues were addressed later during preprocessing and interpolation.

Each participant followed a structured sequence of activities designed to capture normal gait patterns, postural behaviors, and conditions associated with instability. All recordings were performed indoors in a controlled environment to minimize external variability. The activities and their durations are summarized in Table~\ref{tab:protocol}.

Participants first walked at a comfortable but steady pace for 60~seconds along a straight indoor path, turning around as needed to remain within the recording area. They then stood for 60~seconds, during which small voluntary movements were allowed to reflect typical postural sway. A 60-second seated recording followed, also allowing natural repositioning.

To capture transitions between postures, each participant repeatedly stood up from one chair, took a side step, and sat down on another chair for a total of two minutes. This procedure ensured the inclusion of both sit-to-stand and stand-to-sit transitions under realistic movement conditions.

Because instability detection is one of the main goals of the system, additional recordings focused on simulated imbalance. Participants walked in tandem gait by placing one foot directly in front of the other for 60~seconds, a task known to increase mediolateral instability. They also performed single-leg stance on the left foot for 60~seconds with right foot tip-toe support if needed, to mimic conditions that precede a trip or stumble.

Finally, controlled fall simulations were recorded. Participants allowed themselves to fall onto a padded mat from various angles in a safe, supervised manner. The goal was not to recreate the full biomechanics of real-world falls, but to obtain baseline impact patterns for preliminary model development. Future phases of the project may incorporate virtual or mechanical fall simulators to more accurately reproduce fall dynamics without risking participant safety.

\begin{table}[htbp]
\centering
\caption{Summary of data collection protocol.} 
\begin{tabular}{l c}
\hline
\textbf{Activity} & \textbf{Duration} \\
\hline
Walking (normal gait) & 60~s \\
Standing (natural posture) & 60~s \\
Sitting (natural posture) & 60~s \\
Transitions (sit $\rightarrow$ stand $\rightarrow$ sit) & 120~s \\
Unstable near-fall (simulated imbalance) & 120~s \\
Controlled fall simulations & Several trials \\
\hline
\end{tabular}

\label{tab:protocol}
\end{table}

\subsection{Signal Processing and Windowing}

Because the sensor data were transmitted over Wi-Fi, the stream received by the host computer exhibited irregularities in both packet arrival times and sample ordering. To mitigate these issues, the embedded firmware transmitted the data in groups of four consecutive samples per packet. On the host side, the incoming stream was reconstructed by grouping packets of four samples and aligning them with their corresponding timestamps. When packets were missing or arrived out of order, the affected samples were reconstructed using linear interpolation to preserve temporal continuity and maintain a uniform sampling rate.

After signal reconstruction, the dataset was manually labeled. Since the dataset in this initial study was relatively small, activity labels were assigned by visually inspecting the time-domain signals for each activity segment and marking the corresponding ranges. This manual annotation ensured high-quality ground truth labels for baseline model evaluation.

The repaired and labeled time series were then segmented into fixed-length windows for machine learning. A sliding-window approach was used, extracting windows of 1~second (60 samples) with a 50\% overlap between consecutive windows. This overlap improves temporal resolution and helps capture short-duration events such as transitions. The final dataset consisted of 14,400 windows, each represented as a tensor of shape $(60, 22)$, corresponding to 60 time steps and 22 sensor channels (tri-axial accelerometer, tri-axial gyroscope, and 16 plantar pressure values). Before training, all sensor channels were normalized using standardization to reduce inter-sensor scale differences and improve model convergence.

\section{Machine Learning Models}

The goal of this work was to evaluate a range of machine learning models in order to identify an architecture that offers an optimal balance among three key factors: classification accuracy, model size, and inference latency. Since the final system is intended to run entirely on a resource-constrained microcontroller, the chosen model must not only achieve high performance but also remain small enough to fit within the memory limits of an embedded processor and fast enough to support real-time mobility monitoring. To this end, we systematically tested both classical machine learning and modern deep learning models, comparing their predictive performance. Each model is described in detail below.



    
    
    
    
    

\subsection{Logistic Regression}\label{AA}
The first model trained for the purpose of the study was a multinominal Logistic Regression classifier, implemented with scikit-learn’s default lbfgs solver and L2 regularization. The maximum number of iterations was increased to 1000 in order to ensure convergence. Input data included windowed statistical features that were derived from accelerometer, gyroscope, and pressure sensors, all of which were sampled at 60 Hz. The data was segmented using a window of 1 second or 60 samples and a stride of 30 samples which ensured a 50\% overlap. This overlap is necessary for detection of short-duration or transitional movements, which could otherwise be lost if the windows did not overlap. For each window, the mean and standard deviation of each sensor were computed and added to the feature vector. Finally, 10-fold-cross-validation was used to evaluate the performance of the model. 

\subsection{Random Forest}\label{AA}

Unlike the optimized Logistic Regression model, the Random Forest model did not use feature scaling, as it is invariant to the magnitude of the input features. The same 10-fold cross-validation procedure was used. 

To enhance the robustness of the evaluation, rule out any potential overfitting concerns and ensure unbiased results and a more realistic estimate of model generalizability, a second version of the Random Forest model was trained using a grouped cross-validation strategy. This approach grouped consecutive windows together and assigned all data from the same group exclusively to either the training or the testing set. This prevented data leakage that could occur when windows from the same segment were split across folds and used in both the training and testing set, which could artificially inflate performance metrics. 

\subsection{LSTM}\label{AA}

To leverage the temporal structure inherent in the sensor data, we implemented a Long Short-Term Memory (LSTM) model. The LSTM architecture is well-suited for sequential data as it can learn long-range dependencies through its gating mechanisms, which control information flow across time steps.

The model consists of a four-layer unidirectional LSTM with 128 hidden units per layer and a dropout rate of 0.1 applied between layers to reduce overfitting. Each time step receives the 22-dimensional sensor vector  extracted from standardized 1-second windows (60 samples at 60 Hz). The LSTM processes the entire sequence and outputs a hidden state representation from the final layer. This representation is then passed through a two-layer fully connected classifier with architecture 128 → 64 → 6, where ReLU activation and dropout (0.1) are applied between the layers to prevent overfitting.


\subsection{GRU}\label{AA}

The Gated Recurrent Unit (GRU) model was implemented as an alternative to LSTM, offering a simpler gating mechanism while retaining the ability to model temporal dependencies. Unlike LSTM, which uses three gates (input, forget, and output), GRU uses only two gates (reset and update), resulting in fewer parameters and potentially faster training.

The GRU model replaces the LSTM blocks with a four-layer GRU, also using 128 hidden units per layer and 0.1 dropout between layers. The architecture and training procedure are otherwise identical to the LSTM model, with the same fully connected classifier (128 → 64 → 6), AdamW optimizer, learning rate scheduling, gradient clipping, and early stopping criteria. By comparing GRU and LSTM performance, we aimed to assess whether the reduced model complexity of GRU could maintain competitive accuracy while offering computational advantages for embedded deployment.

\subsection{CNN-LSTM}\label{AA}

To combine the benefits of both spatial feature extraction and temporal modeling, we developed a hybrid CNN-LSTM architecture. Convolutional Neural Networks (CNNs) are effective at extracting local patterns from raw sensor signals, while LSTMs excel at capturing temporal dependencies across the entire sequence.

The CNN-LSTM model first applies two one-dimensional convolutional blocks over the temporal dimension. The first convolutional layer transforms the 22 input channels to 64 feature maps using a kernel size of 5, followed by ReLU activation and max pooling with a factor of 2. The second convolutional layer further increases the representation to 128 feature maps using the same kernel size and pooling strategy. These convolutional blocks extract local spatio-temporal patterns from the raw sensor sequences, reducing the effective sequence length while enriching the feature representation.

The resulting feature sequence is then fed into a four-layer LSTM with 128 hidden units and 0.1 dropout, which models the temporal evolution of the extracted features. The final hidden state from the LSTM is passed through the same two-layer fully connected classifier (128 → 64 → 6) with ReLU activation and dropout. Training follows the same protocol as the LSTM and GRU models, using AdamW optimization, gradient clipping, learning rate scheduling, and early stopping based on validation performance.

\subsection{Transformer}\label{AA}

The Transformer model was implemented to evaluate whether self-attention mechanisms could outperform recurrent architectures in capturing temporal dependencies for mobility monitoring. Transformers have demonstrated strong performance in sequence modeling tasks, as they allow each time step to attend to all other time steps in the sequence, potentially capturing global patterns more effectively than LSTMs or GRUs. The model operates on the same standardized 1-second sensor windows. The 22-dimensional input at each time step is first projected to a 128-dimensional embedding through a linear layer. Fixed sinusoidal positional encodings are then added to these embeddings to provide temporal information, as Transformers do not inherently encode sequence order.

The encoder consists of four Transformer encoder layers, each with eight attention heads and a 512-dimensional feed-forward sub-layer. Dropout of 0.1 is applied within each layer to prevent overfitting. After processing through the encoder, global average pooling is applied over the time dimension to produce a fixed-size representation, which is then passed through the same two-layer fully connected classifier (128 → 64 → 6) with dropout.

\section{Results and Discussion}

\begin{table*}[htbp]
\centering
\caption{Performance comparison of all machine learning models. The table reports validation metrics include Accuracy, Precision, Recall, F1-score, and ROC--AUC, averaged across all activity classes.}
\begingroup
\setlength{\tabcolsep}{3pt}
\begin{tabular*}{\textwidth}{@{\extracolsep{\fill}}lccccc}
\hline
\textbf{Model} & \textbf{Accuracy} & \textbf{Precision} & \textbf{Recall} & \textbf{F1} & \textbf{ROC--AUC} \\
\hline
Logistic Regression (Baseline) & 68.27 & 68.50 & 68.27 & 68.13 & 0.9218 \\
Logistic Regression (Optimized) & 70.38 & 70.43 & 70.38 & 70.06 & 0.9311 \\
Random Forest & 92.16 & 92.38 & 92.16 & 92.17 & 0.9941 \\
Random Forest (Grouped CV) & 89.15 & 89.39 & 89.15 & 89.13 & 0.9884 \\
LSTM & 94.82 & 94.82 & 94.81 & 94.81 & 0.9939 \\
GRU & 94.05 & 94.10 & 94.09 & 94.07 & 0.9928 \\
CNN-LSTM & 96.21 & 96.08 & 96.29 & 96.16 & 0.9956 \\
Transformer & 94.47 & 94.52 & 94.48 & 94.49 & 0.9945 \\
\hline
\end{tabular*}
\endgroup

\label{tab:model_comparison}
\end{table*}
For performance evaluation, we adopted the Leave-One-Subject-Out Cross-Validation (LOSO-CV) method to ensure the model's ability to generalize to unseen users. In this approach, we train the model using data from 14 subjects and evaluate it on the data of the remaining subject. We repeat this procedure 15 times, once for each subject, and report the average performance metrics across all folds.  

Across all evaluated models, it is clear that better performance was achieved as the architectures increased in capacity to capture non-linear relationships and temporal dependencies in the sensor data. The baseline and optimized Logistic Regression models achieved accuracies of 68.27\% and 70.38\%, respectively, and were used only as initial benchmarks. Random Forest models showed a significant improvement, reaching 92.16\% accuracy when standard cross-validation was used and 89.15\% under grouped cross-validation. The results of these models highlighted the benefits of non-linear feature interactions and revealed the importance of preventing temporal data leakage.

Among the deep learning models evaluated, the CNN-LSTM architecture achieved the best performance with 96.21\% test accuracy, followed closely by the LSTM at 94.83\%. The Transformer and GRU models achieved 94.47\% and 94.05\%, respectively. These results suggest that for smart insole-based mobility monitoring, hybrid architectures that combine local feature extraction with temporal modeling are particularly effective. The superior performance of CNN-LSTM can be attributed to its ability to first extract meaningful local patterns from the multivariate sensor signals through convolution, then model the temporal evolution of these features through LSTM layers. The standalone LSTM also performed well, indicating that the temporal dependencies in the data are crucial for accurate classification. The relatively lower performance of the Transformer model may be attributed to the limited dataset size, as Transformers typically require larger amounts of training data to fully leverage their capacity. 

Furthermore, we performed the sensor importance permutation analysis. The top 5 sensor, in the order of importance, are pressure pads R4, R12, R2, R16, and z-axis acceleration, which corresponds to front-middle, side, toe, and heel contact points. Re-trained the CNN-LSTM model with only these 5 channels, we obtained an accuracy of 94.15\%, that is about 2.32\% degradation from the original model with 22 sensors.   




However, some limitations remain. First, the present dataset was collected from healthy adults, limiting the model’s ability to capture the special gait characteristics that are present in individuals diagnosed with dementia. For future work, we will expand our dataset by collecting data from patients diagnosed with dementia, to better capture the gait variability and fall risk of the targeted population. Second, the insole prototype has a constrained battery life of 2 to 3 hours. We are actively working on design optimization and power management to extend the device's battery life for full-day monitoring. Finally, the machine learning models need to be evaluated on the embedded hardware for real-time applications. We will opt to use a smaller model such as LSTM if the CNN model cannot fit on the microprocessor due to memory constraints.     

\section{Conclusions}

This work introduced and evaluated a smart insole system for mobility monitoring and fall-risk management. The results from our implementation of classical machine learning and deep learning models showed that the system can reliably distinguish between different activities, with the CNN–LSTM architecture achieving the highest accuracy of 96.21\%.  

Our proposed method has a number of advantages. First, embedding the sensing hardware directly into an insole ensures comfort, consistency of use, and minimal cognitive burden for dementia patients that current wearable sensors do not provide. Second, combining IMU and pressure data enables robust recognition of our desired activities, like walking, sitting, standing, transitions, instability, and fall. Finally, this feasibility study demonstrates potential on a controlled dataset of healthy adults; clinical validation for dementia patients remains as future work.


\end{document}